\documentclass[12pt]{article}
\usepackage{amsmath}
\usepackage{amssymb}
\usepackage{xcolor}
\usepackage[mathcal]{euscript}
\usepackage{graphicx}
\begin{document}

\title{On the Onset of a Magnetic Field in a Primordial Interstellar Cloud}
                   
\author{Mayer Humi\\
Department of Mathematical Sciences\\
Worcester Polytechnic Institute\\
100 Institute Road\\
Worcester, MA  01609,USA\thanks{e-mail: mhumi@wpi.edu}}

\maketitle
\thispagestyle{empty}

\begin{abstract}

The formation of the solar system and similar systems throughout
the galaxy remains the subject of several theories which consider
the evolution of a primitive interstellar cloud under gravity.
In this paper we address the impact that an electrostatic electric charge 
might have on the evolution of a cloud which is composed of incompressible 
stratified fluid. In particular we consider the possible onset of a 
magnetic field within the cloud. Such a magnetic field might herald the 
formation of a protostar within the cloud. To study the strength of this 
field and its dependence on the initial mass distribution within the cloud
we use the axi-symmetric Euler-Poisson equations
coupled to the ideal magnetohyrodynamic equations under the assumption that
the current density term is small.

\end{abstract}


\newpage

\section{Introduction}

The formation and evolution of the Solar system was and continues to be an 
issue addressed by philosophers and astronomers, ever since the time of the 
Renaissance. Below, we review briefly the theories and models that were 
introduced in the past about the formation of the planets within the
Solar system.

In 1755 Emmanuel Kant attempted to formulate a physical model for the
solar system’s origin that was based on Newton’s law of gravity.
According to this model the Sun was once surrounded by a gaseous nebula
and the planets were formed somehow due to local mass concentrations within 
this nebula. Following in the footsteps of Kant,
Pierre S. de Laplace conjectured \cite{LPS} that originally the Sun-nebula
consisted of a cloud with initial radius exceeding the orbit of Uranus.
As the cloud cooled off, it contracted inwards and proceeded to cast off a
family of gas rings, one at the orbit of each present-day planet.

Today there are several modern-day theories about planet formation
e.g ”Accretion theory” \cite{MWH,AP2,MH6,MH7},
”The Modern Nebular theory” \cite{MWH},
”The Modern Laplacian theory” \cite{HDT,AP1,AP2},
and others \cite{GPK,WCF,GHG,DWJ,JJL,AMR}.
However all these models consider the evolution of the primordial cloud
and the formation of a protostar as due entirely to self-gravitation. 

Due the pioneering works of Alfven et al
\cite{AHC2,AHC3,AHC4} 
the impact of electromagnetic fields in astrophysical context
was addressed by several monographs \cite{ZRS,LML,JPF}. 
Furthermore the impact of magnetic fields, plasma and turbulence on 
the formation and evolution of stars became a fertile and active area of 
research with numerous publications (we quote here a few)
\cite{MLS,JRD,WBP,PBD,SSM,KMF,FKM,BKT}. Furthermore a long list of 
sophisticated and complex computer codes is available to 
simulate the magnetohydrodynamic (MHD) effects  
on the formation and evolution of stars e.g ATHENA++, RAMSES, and PLUTO.
(For a more complete list see.\cite{CDS1,CDS2}). 

The main objective of this paper is to explore (semi-analytically) the onset 
and strength of this magnetic field within an elecrostatically charged 
primordial cloud. Such a magnetic field might facilitate the 
{\bf very early stages} of protostar formation within the cloud\cite{KMF,FKM}.

To achieve these objectives we apply the analytic results that were derived 
in our previous paper \cite{MH1} about the flow in an axisymetric cloud.
The governing  equations are reduced then to one differential equation for 
the mass density $\rho$ which is coupled then to the ideal magnetohyrodynamic 
equations \cite{JPF}.

Three different initial mass distributions with four different ionization 
levels within the cloud are considered. These are $\rho=1-as^2$, $\rho=1-as/10$
and $\rho=1-a\sqrt{s}$ (where $s$ is the radius and $a$ is a parameter). 
Furthermore a complete analytic solution is derived for the special case where 
$\rho$ is a constant. Consequently we obtain insights about the onset and
strength of the magnetic field within a primordial cloud under different 
ionization levels, initial mass distributions and profiles.   

The plan of the paper is as follows: Sec. $2$ contains a brief summary of 
our previous analytic results. Sec. $3$ discusses the required modifications 
in this formalism due to the presence of an electrostatic charge within 
the cloud. Sec. $4$ presents cases where the time evolution of the flow
can be decoupled from it spatial profile and thus reduce the original 
system of partial differential equations to a system of ordinary differential 
equations which are then reduced further to one differential equation for 
$\rho$. Sec. $5$ presents the explicit equations for the magnetic field and 
Sec. $6$ the results of the simulations. We end up with some conclusions 
in Sec. $7$.

\setcounter{equation}{0}
\section{Short Summary of Previous Results}

In \cite{MH1} we considered the evolution of a 
self gravitating inviscid 
incompressible stratified fluid (with no electric charge). In addition 
we assumed that the cloud is axi-symmetric. 
The hydrodynamic equations that govern the time evolution of this flow in 
an inertial frame of reference are \cite{BVS} 
for a more complete list of references see \cite{MH1}
In the following all variables are assumed to be {\bf dimensionless due to 
proper scalings} \cite{MH1}. 
\begin{equation}
\label{2.1}
\nabla \cdot {\bf v} = 0,
\end{equation}
\begin{equation}
\label{2.2}
\rho_t+{\bf v} \cdot \nabla\rho = 0,
\end{equation}
\begin{equation}
\label{2.3}
\rho{\bf v}_t+\frac{1}{2}\rho\nabla({\bf v}\cdot{\bf v})+
\rho(\nabla\times{\bf v})\times {\bf v} = 
-\nabla p -\rho \nabla \Phi_g, 
\end{equation}
\begin{equation}
\label{2.4}
\nabla^2 \Phi_g = 4 \pi{\it G}\rho.
\end{equation}

where ${\bf v}=(u,v,w)$ is the fluid velocity, $\rho$ is mass density, 
$p$ is the pressure, $\Phi_g$ is the gravitational potential and {\it G} is 
the gravitational constant. The momentum equations (\ref{2.3}) are 
written in Lambs's form. Subscripts denote differentiation with respect
to the indicated variable.  

We now restrict our discussion to interstellar clouds which are axi-symmetric.
Without loss of generality, we shall assume henceforth that this axis
of symmetry coincides with the z-axis. Under this assumption, it is
expeditious to treat the flow in  a cylindrical coordinate
system. In standard cylindrical coordinates $(r,\theta,z)$, 
we then have (due the symmetry) ${\bf v}= {\bf v}(r,z)$,  i.e. the flow 
and the other functions that appear in (\ref{2.1})-(\ref{2.4}) are
independent of the angle $\theta$. 

{\bf We note that all functions in this paper will be assumed to be smooth. 
Furthermore for the rest of this paper we exclude from our discussion 
the exceptional static case where ${\bf v}={\bf 0}$}. 

Following a lengthy process, it can be shown \cite{MH1} that in standard 
cylindrical coordinates \eqref{2.1}-\eqref{2.4} can be reduced to three 
equations. These are \eqref{2.4} and 
\begin{equation}
\label{2.9}
\rho_t+u\rho_r+w\rho_z=0.
\end{equation}
\begin{eqnarray}
\label{2.19}
&&(\rho w_t)_r-(\rho u_t)_z+J\{\rho,\frac{u^2+w^2}{2}\}+ 
\frac{\rho_t}{r}\left(\nabla^2 \psi-2\frac{\psi_r}{r}\right)+ \\ \notag
&&\rho J\left\{\psi,\frac{1}{r^2}\left(\nabla^2\psi-\frac{2}{r}\frac{\partial \psi}{\partial r}\right)\right\}=-J\{\rho,\Phi\}-J\{\rho,\frac{H(\rho)}{r^2}\}.
\end{eqnarray}
In these equations $\psi$ is the Stokes stream function which satisfies
\begin{equation}
\label{2.8}
u=\frac{1}{r}\frac{\partial \psi}{\partial z},\,\,\, w=-\frac{1}{r}\frac{\partial \psi}{\partial r}.
\end{equation}
$S(\rho)$ is some function of $\rho$ which can be viewed as a 
"gauge function"  and for any two functions $f,\,g$
$$
J\{f,g\}=\frac{\partial f}{\partial r}\frac{\partial g}{\partial z}-
\frac{\partial f}{\partial z}\frac{\partial g}{\partial r}.
$$
The function $H(\rho)$ is defined by
\begin{equation}
\label{2.14a}
H(\rho)=\frac{f^2}{2}+\rho f\,f_{\rho}.
\end{equation}
and $v=\frac{f(\rho)}{r}$. (For the justification of this relation see 
equations (3.10)-(3.12) in \cite{MH1}.

To simplify \eqref{2.19} we  shall assume that the flow satisfies
$u_z-w_r=0$. Under this assumption the vector field 
$$
{\bf W}=u(t,r,z){\bf e}_r + w(t,r,z){\bf e}_z,
$$
satisfies
\begin{equation}
\label{3.15}
\nabla \times {\bf W}=(u_z-w_r){\bf e}_{\theta}= {\bf 0}.
\end{equation}
Hence there exists a potential function $\eta$ which satisfies
\begin{equation}
\label{3.15a}
\nabla \eta={\bf W}=u(t,r,z){\bf e}_r + w(t,r,z){\bf e}_z
\end{equation}
Expressing $u,\,w$ in terms of $\eta$, (\ref{2.19})
simplifies and we have
\begin{equation}
\label{3.16}
\eta_t+\frac{1}{2}(\eta_r^2+\eta_z^2)=-\Phi-\frac{H(\rho)}{r^2} + S(\rho).
\end{equation}
Thus the relevant equations for the time dependent model under these 
assumptions are (\ref{2.4}), (\ref{2.9}), and (\ref{3.16}).

In spherical coordinates $(s,\phi,\theta)$ these equations take the following
form:
\begin{equation}
\label{3.17}
\rho_t+\eta_s\rho_s+\frac{\eta_{\phi}\rho_{\phi}}{s^2}=0,
\end{equation}
\begin{equation}
\label{3.18}
\eta_t+\frac{1}{2}[(\eta_s)^2+\frac{(\eta_{\phi})^2}{s^2}]=
-\Phi_g-\frac{H(\rho)}{(s\sin\phi)^2}+S(\rho).
\end{equation}
\begin{equation}
\label{3.19}
\nabla^2\Phi_g=4\pi G\rho, 
\end{equation}
In the following we let $H(\rho)$ and $S(\rho)$ to be zero.
\setcounter{equation}{0}
\section{Interstellar Cloud with Electrostatic Charge}

For a cloud with an electric charge \eqref{2.4} has to modified to include the 
electrostatic force
\begin{equation}
\label{4.1)}
\rho{\bf v}_t+\frac{1}{2}\rho\nabla({\bf v}\cdot{\bf v})+
\rho(\nabla\times{\bf v})\times {\bf v} = -\nabla p + f_g + f_e
\end{equation}
where $f_g$, $f_e$ represent respectively the
gravitational and electrostatic forces which can be expressed as the gradients
of the gravitational and electrostatic potentials $\Phi_g$ and $\Phi_e$
The gravitational potential satisfies Poisson equation \eqref{2.4}. Hence,
$$
f_g=-\rho \nabla \Phi_g.
$$
To derive an expression for the electrostatic potential we shall
assume that the net charge at any point within the cloud is proportional to
the mass density at that point viz. $\alpha(t,{\bf x})\rho(t,{\bf x})$.

The Electrostatic field $E(t,{\bf x}) $ satisfies 
$$
E=-\nabla \Phi_e
$$
But by Maxwell equations,
$$
\nabla\cdot E= \alpha\rho.
$$
(In this equation we absorbed the medium permeability by $\alpha$).
Hence,
\begin{equation}
\label{4.2}
\nabla^2\Phi_e=-\alpha\rho,
\end{equation}
and
$$
f_e=-\alpha\rho\nabla\Phi_e.
$$
Thus the forcing term due to the combined effect of gravity and electric field 
is
$$
F=f_g+f_e=-\rho \nabla\Phi_g - \alpha\rho\nabla\Phi_e=
-\rho\nabla(\Phi_g+\alpha\Phi_e)=-\rho\nabla\Phi
$$
where $\Phi_g$ and $\Phi_e$ satisfy respectively \eqref{2.4} and \eqref{4.2}
and hence,
\begin{equation}
\label{4.3}
\nabla^2 \Phi=GG\rho
\end{equation}
where $GG=4\pi G-\alpha$.
We observe that \eqref{2.4} and \eqref{3.18} remain unchanged except 
that $\Phi$ replaces $\Phi_g$.

We note that this formulation about the effect of the electric charge
implies the "electrostatic approximation" \cite{MON} 
viz. the cloud exhibits no 
significant time-varying magnetic fields.Thus if magnetic fields or 
electric currents do exist they must change with time only very slowly.
As a result the coupling between the electrostatic and magnetic fields
can be ignored (approximately). 

Under the assumptions of ideal Magnetohydrodynamics (MHD) the resistive term 
in Ohm law which is proportional to the electric current is assumed to 
"vanish". Thus dissipation effects can be safely neglected, at least during 
the early collapse phase of the primordial gas cloud. \cite{SSM}(

The equation for the evolution of the (non-dimensional) magnetic field within
the cloud simplifies and we have
\begin{equation}
\label{4.4}
\frac{\partial {\bf B}}{\partial t}=\nabla\times({\bf v}\times{\bf B})
\end{equation}

To summarize : Subject to our assumptions, the evolution of the cloud 
is determined by the solution of \eqref{3.17},\eqref{3.18},\eqref{4.3} and 
\eqref{4.4}.

\setcounter{equation}{0}
\section{Reductions of the Flow Equations}

In this section we shall assume that throughout its (early) 
evolution the primordial cloud remains spherical. Under this assumption 
it is appropriate to explore solutions where all variables that appear in 
our model equations are functions of the radial coordinate $s$ and time $t$.
Three special cases will be considered. For these cases 
the nonlinear system of partial differential equations \eqref{3.17},
\eqref{3.18},\eqref{4.3} can be reduced, under proper assumptions, to a 
system of ordinary differential equations.

In the following we present several of these reduction.

{\bf Case 1}: At the very early stages of evolution of an interstellar cloud
it might be reasonable to approximate $\rho$ as a constant. Under this
assumption \eqref{3.17} is satisfied and
\begin{equation}
\label{5.11}
\Phi(s) =-\frac{GG}{6}\rho(3R^2-s^2)
\end{equation}
where $R$ is the cloud radius.

Assuming that $\eta(s,t)=F(s)+G(t)$ we obtain from \eqref{3.18} (with $\Phi_g$
replaced by $\Phi$)
\begin{equation}
\label{5.12}
\frac{d}{d t}G \! \left(t \right)+\frac{\left(\frac{d}{d s}F \! \left(s \right)\right)^{2}}{2}-\frac{\rho  \left(3 \mathit{R}^{2}-s^{2}\right) GG}{6}=0
\end{equation}
To induce separation of variables for this equation we let
$\frac{d}{d t}G=\lambda$, \eqref{5.12} becomes
\begin{equation}
\label{5.13}
\frac{\left(\frac{d}{d s}F \! \left(s \right)\right)^{2}}{2}-\frac{\rho  \left(3 \mathit{R}^{2}-s^{2}\right) GG}{6}+\lambda=0
\end{equation}
Hence,
\begin{equation}
\label{5.14}
G(t)=\lambda t+ c_1
\end{equation}
\begin{equation}
\label{5.15}
F(s)=\frac{s \sqrt{3 \rho  \left(3 R^{2}-s^{2}\right) \mathit{GG} -18 \lambda}}{6}+\frac{\left(\mathit{GG} \,R^{2} \rho -2 \lambda \right) \sqrt{3}\, \arctan \! \left(\frac{\sqrt{\rho  \mathit{GG}}\, s}{\sqrt{\rho  \left(3 R^{2}-s^{2}\right) \mathit{GG} -6 \lambda}}\right)}{2 \sqrt{\rho  \mathit{GG}}}+c_2
\end{equation}
where  $c_1,\, c_2$ are integration constants.

{\bf Case 2}: Assume that
\begin{equation}
\label{5.1}
\eta(t,s)=G(t)F(s),\,\, \rho(t,s)=g(t)f(s),\,\, \Phi(t,s)=g(t)\phi(s)
\end{equation}
and 
\begin{equation}
\label{5.2}
\frac{dG(t)}{dt}=\lambda G(t)^2,\,\,\, g(t)=\nu G(t)^2
\end{equation}
where $\lambda$ and $\nu$ are (arbitrary) nonzero constants.
Hence
\begin{equation}
\label{5.2a}
G(t)=\frac{1}{-\lambda t + c_1},\,\,\, g(t)=\frac{\nu}{(-\lambda t + c_1)^2}.
\end{equation}

Since $f(s)$ is time-independent and $g(t)$ is time decreasing function
the cloud density $\rho$ is decreasing in time. This can be interpreted by the
undergoing process in the cloud whereby its mass is being absorbed by 
the protostar.As a side note we observe that these expressions for 
$G(t)$ and $g(t)$ justify the electrostatic approximation \cite{MON}

Substituting these assumptions in \eqref{3.17},\eqref{3.18} and \eqref{4.3}
we derive after some algebra the following system of equations for 
$F(s)$, $f(s)$ and $\phi(s)$.
\begin{equation}
\label{5.3}
\left(\frac{d}{d s}F \! \left(s \right)\right) \left(\frac{d}{d s}f \! \left(s \right)\right)+2\lambda f \! \left(s \right) =0,
\end{equation}
\begin{equation}
\label{5.4}
\frac{\left(\frac{d}{d s}F \! \left(s \right)\right)^{2}}{2}+\lambda F \! \left(s \right) +\nu\phi \! \left(s \right) =0.
\end{equation}
\begin{equation}
\label{5.5}
\frac{d^{2}}{d s^{2}}\phi \! \left(s \right) +\frac{2 \left(\frac{d}{d s}\phi \! \left(s \right)\right)}{s}
-GG f \! \left(s \right)=0,
\end{equation}

Thus \eqref{5.3},\eqref{5.4} and \eqref{5.5} form a system of three
differential equations for $F(s),\,f(s),\,\phi(s)$. 

By processes of elimination it is possible to derive from these three equations
a third order equation for $f(s)$ as follows: 
First solve \eqref{5.4} for $\phi(s)$ and substitute in \eqref{5.5} which yields:
\begin{equation}
\label{5.5a}
\left(s\frac{d^{3}F}{d s^{3}} +2 \frac{d^{2}F}{d s^{2}} +2 \lambda \right) \left(\frac{dF}{ds}\right) +s \left(\frac{d^{2}F}{ds^{2}}\right)^{2}+\lambda s \left(\frac{d^{2}F}{ds^{2}}\right)+\nu s\mathit{GG}f =0
\end{equation}
Then use \eqref{5.3} to solve for $\frac{dF}{ds}$ and substitute in \eqref{5.5a}
which leads to the following third order equation for $f(s)$. 
\begin{eqnarray}
\label{5.5b}
&&4 \lambda^{2} s f^{2} \left(\frac{df}{ds}\right) \left(\frac{d^{3}f}{ds^3}\right)-2 \lambda^{2} f \left(\frac{d^{2}f}{d s^{2}}\right) \left(6 s f  \left(\frac{d^{2}f}{ds^{2}}\right)-5 s \left(\frac{df}{d s}\right)^{2} -4 f \left(\frac{df}{ds}\right)\right)  \nonumber \\
&&-\left(\frac{df}{ds}\right)^{3} \left(s \left(\nu\mathit{GG} f +2 \lambda^{2}\right) \left(\frac{df}{ds}\right)+4\lambda^{2} f \right)=0.
\end{eqnarray}
This equation provides a better setup for the simulation of this problem. 
It requires initial and boundary conditions only for the mass density and 
it derivatives. On the other hand equations \eqref{5.3}-\eqref{5.5} require 
initial and boundary conditions on three different physical entities.
(In thee following the parameter $\nu$ will be absorbed in $GG$.)

In the next section MATLAB function "bvp5c" will be used to solve this 
equation for $f(s)$ with proper initial and boundary conditions 
and then use this solution to calculate the resulting magnetic field..

{\bf Case 3}
Here we use the same assumptions as in \eqref{5.1}. In addition we assume that
\begin{equation}
\label{5.6}
\frac{\partial\rho(t, s)}{\partial s} \neq 0,\,\,\,  
\frac{\partial\rho(t, s)}{\partial t} \neq 0. 
\end{equation}
However the assumptions made in \eqref{5.2} are replaced by,
\begin{equation}
\label{5.7a}
\frac{dg(t)}{dt}=2\beta G(t)g(t)
\end{equation}
\begin{equation}
\label{5.7b}
\frac{dG(t)}{dt} = \beta G(t)^2,\,\,\,
\end{equation}
\begin{equation}
\label{5.7c}
G(t)^2= g(t)
\end{equation}
Solving \eqref{5.7b} and \eqref{5.7c} for $G(t)$ and $g(t)$ we find that
\begin{equation}
\label{5.8}
G(t)=\frac{1}{c-\beta t},\,\,\,g(t)=\frac{1}{(c-\beta t)^2}
\end{equation}
where $c$ and $\beta$ are arbitrary constants. Equation
\eqref{5.7a} is satisfied then by default.

Using the assumptions made by \eqref{5.1} in \eqref{3.17} and applying 
\eqref{5.7a} leads to
\begin{equation}
\label{5.9}
\left(\frac{d}{d s}F \! \left(s \right)\right) \left(\frac{d}{d s}f \! \left(s \right)\right)+2\beta f \! \left(s \right) =0
\end{equation}
To derive a second equation we solve \eqref{3.17} for 
$\frac{\partial \eta}{\partial s}$ and substitute in \eqref{3.18}.
Applying \eqref{5.1} and \eqref{5.7a}, \eqref{5.7b}, \eqref{5.7c} to the resulting equation we obtain.
\begin{equation}
\label{5.10}
\left(F \! \left(s \right) \beta +\phi \! \left(s \right)\right) \left(\frac{d}{d s}f \! \left(s \right)\right)^{2}+2\beta^{2}f \! \left(s \right)^{2}=0.
\end{equation}
Thus under present assumptions  \eqref{5.9},\eqref{5.10} and \eqref{5.5}
form a system of differential equations for $F(s),\,f(s),\,u(s)$. 

By a process of elimination similar to the one in case $2$ one can derive 
the following third order equation for $f(s)$;
\begin{eqnarray}
\label{5.21}
&&4s f^{2} \left(\frac{df}{ds}\right) \left(\frac{d^{3}f}{ds^{3}}\right)
-2f\left(\frac{d^{2}f}{ds^{2}}\right) \left(6sf \left(\frac{d^{2}f}{ds^{2}}\right)-5s \left(\frac{df}{ds}\right)^{2} -
4f \left(\frac{df}{ds}\right)\right)-  \nonumber \\
&&\frac{1}{\beta^2}\left(\frac{df}{d s}\right)^{3} \left(\mathit{GG}s f \left(\frac{df}{ds} \right)+2 \beta^{2} s\left(\frac{df}{ds}\right) +4\beta^2 f\right)=0.
\end{eqnarray}
As in Case $2$ we shall use MATLAB function "bvp5c" to solve this equation
for  $f(s)$ with proper initial and boundary conditions.

\setcounter{equation}{0}
\section{ Equations for the Magnetic Field {\bf B}}

In our setting $\eta=\eta(t,s)$ and the fluid flow is 
${\bf v}(t,s)=\nabla(\eta(t,s))$.
Hence the flow field has only one component $v(t,s) $ along ${\bf e}_s$.
Rewriting \eqref{4.4} for the components of the magnetic field (in spherical 
coordinates) we obtain, 
\begin{equation}
\label{6.1}
{\bf B}=BR(t,s){\bf e}_r+BS(t,s){\bf e}_{\phi}+BT(t,s){\bf e}_{\theta}
\end{equation}

\begin{equation}
\label{6.2}
\frac{\partial}{\partial t}\mathit{BR} \! \left(t , s\right) = 
\frac{\left(\frac{\partial}{\partial s}\eta \! \left(t , s\right)\right) \mathit{BS} \! \left(t , s\right) \cot \! \left(\phi \right)}{s}
\end{equation}

\begin{equation}
\label{6.3}
\frac{\partial}{\partial t}\mathit{BS} \! \left(t , s\right) = 
-\left(\frac{\partial}{\partial s}\eta \! \left(t , s\right)\right) \left(\frac{\partial}{\partial s}\mathit{BS} \! \left(t , s\right)\right)-\left(\frac{\partial^{2}}{\partial s^{2}}\eta \! \left(t , s\right)+\frac{\frac{\partial}{\partial s}\eta \! \left(t , s\right)}{s}\right) \mathit{BS} \! \left(t , s\right)
\end{equation}

\begin{equation}
\label{6.4}
\frac{\partial}{\partial t}\mathit{BT} \! \left(t , s\right) = 
-\left(\frac{\partial}{\partial s}\eta \! \left(t , s\right)\right) \left(\frac{\partial}{\partial s}\mathit{BT} \! \left(t , s\right)\right)-\left(\frac{\partial^{2}}{\partial s^{2}}\eta \! \left(t , s\right)+\frac{\frac{\partial}{\partial s}\eta \! \left(t , s\right)}{s}\right) \mathit{BT} \! \left(t , s\right)
\end{equation}

We note that \eqref{6.2} implies that the strength of $BR(t,s)$ depends
on the angle $\phi$.

Since \eqref{6.3} and \eqref{6.4} are the same we present in the following
only the solution of \eqref{6.3} (which is then applied to \eqref{6.2}).

\setcounter{equation}{0}
\section{Solutions} 

We consider solutions for each the three cases discussed in Sec. $3$.

{\bf Case 1}: In this case $\eta(s,t)=F(s)+G(t)$ and the expressions for 
$G(t)$ and $F(s)$ are given by \eqref{5.14} and \eqref{5.15} respectively.
Hence
\begin{equation}
\label{6.5}
\frac{\partial \eta}{\partial s}=\frac{dF}{ds}=\frac{\sqrt{3}\, \sqrt{\rho  \left(3 R^{2}-s^{2}\right) \mathit{GG} -6 \lambda}}{3},\,\,
\frac{\partial^2 \eta}{\partial s^2}=\frac{d^2F}{ds^2}
\end{equation} 
Therefore \eqref{6.3} takes the following form 
\begin{equation}
\label{6.6}
\frac{\partial}{\partial t}\mathit{BS} \! \left(t , s\right) = 
-\left(\frac{d}{d s}F \! \left(s \right)\right) \left(\frac{\partial}{\partial s}\mathit{BS} \! \left(t , s\right)\right)-\left(\frac{d^{2}}{d s^{2}}F \! \left(s \right)+\frac{\frac{d}{d s}F \! \left(s \right)}{s}\right) \mathit{BS} \! \left(t , s\right)
\end{equation}
Since the coefficients of this equation are independent of $t$ it is
natural to let $BS(t,s)=BP(s)PT(t)$. It follows then that
\begin{equation}
\label{6.7}
\frac{dPT(t)}{dt}=\mu PT(t)
\end{equation}
\begin{equation}
\label{6.8} 
\left(\frac{d}{d s}F \! \left(s \right)\right) \left(\frac{d}{d s}\mathit{BP} \! \left(s \right)\right)+\left(\frac{d^{2}}{d s^{2}}F \! \left(s \right)+\frac{\frac{d}{d s}F \! \left(s \right)}{s}+\mu \right) \mathit{BP} \! \left(s \right)=0
\end{equation}
The solution of \eqref{6.8} for BP(s) is
\begin{equation}
\label{6.9}
BP(s)=C\frac{{\mathrm e}^{-\left(\int \frac{\mu}{\frac{d}{d s}F \left(s \right)}d s \right)}}{\left(\frac{d}{d s}F \! \left(s \right)\right) s}
\end{equation}
Where  $C$ is a constant and 	
\begin{equation}
\label{6.9a}
\int\frac{1}{\frac{dF}{ds}}ds=
\frac{\sqrt{3}\, \arctan \! \left(\frac{\sqrt{\rho  \mathit{GG}}\, s}{\sqrt{\rho  \left(3 R^{2}-s^{2}\right) \mathit{GG} -6 \lambda}}\right)}{\sqrt{\rho  \mathit{GG}}}
\end{equation}

Substituting for $BS(t,s)$ in \eqref{6.2} and then assuming that
$BR(t,s)=BR(s)PT(t)$ leads to the following equation for $BR(s)$
\begin{equation}
\label{6.10} 
\mathit{BR} \! \left(s \right) = 
\frac{\left(\frac{d}{d s}F \! \left(s \right)\right) \mathit{BP} \! \left(s \right) \cot \! \left(\phi \right)}{\mu  s}
\end{equation}

Thus for this case we do have a complete analytic solution for the flow and the
magnetic field within the cloud.

To provide a visual feedback on these results we performed a simulation
of these equations with the following four sets of parameters
$$
\rho=1,\,\,R=1,\,\,GG=(1.2, 1, 0.8, 0.6),\,\,\mu=(3.75, 5, 8, 10),
\,\,\lambda=(0.4,0.333, 0.266, 0.2)
$$
(The value of $\lambda$ was chosen so that $v(s)=0$ at $R=1$.)
 
Figure $1$ displays the solutions for the flow field $v(s)=\frac{dF}{ds}$.
Figure $2$ displays the solutions for the corresponding $BP(s)$.
This figure demonstrates that the magnetic field has a spike 
around $s=0$.
\begin{figure}[ht!]
\includegraphics[scale=1,height=160mm,angle=0,width=180mm]{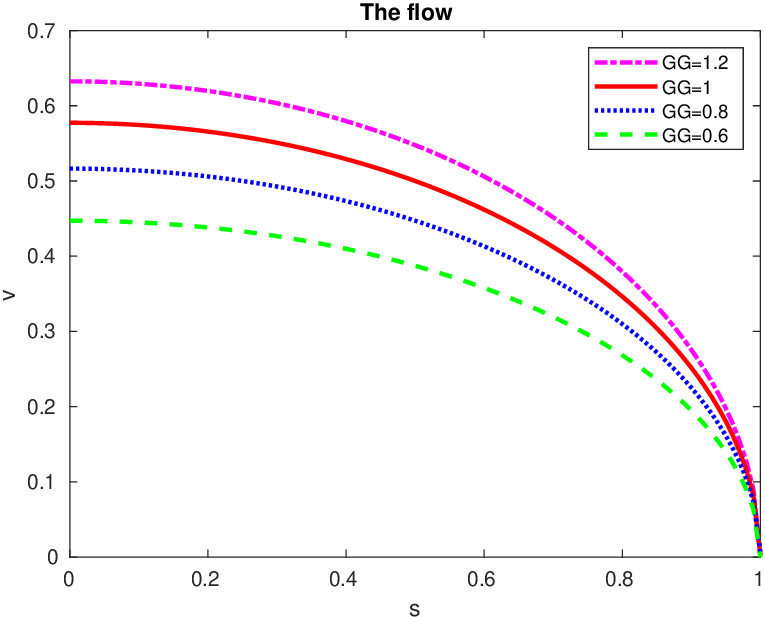}
\caption{Case 1:The flow as a function of $s$ when $\rho$ is constant}
\end{figure}
\begin{figure}[ht!]
\includegraphics[scale=1,height=160mm,angle=0,width=180mm]{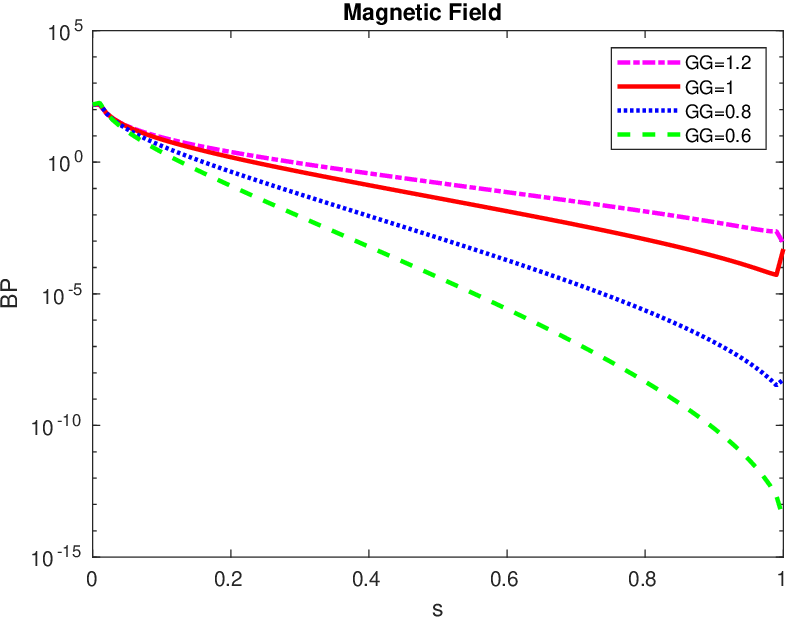}
\caption{Case 1:The magnetic field as a function of $s$ when $\rho$ is constant}
\end{figure}

\subsection{\bf Case 2 and Case 3}

The treatments of these two cases is similar since in both cases one has
to solve, first, numerically \eqref{5.5b} 
for Case $2$ and \eqref{5.21} for case $3$. 
Then use $\eta(t,s)=F(s)G(t)$ (in contrast to case $1$ where 
$\eta(t,s)=F(s)+G(t)$) to compute $BS(t,s)$. 

Substituting  $F(s)G(t)$ for $\eta(t,s)$ in \eqref{6.3} yields,
\begin{equation}
\label{6.11}
\frac{\partial}{\partial t}\mathit{BS} \! \left(t , s\right) = 
\left[-\left(\frac{d}{d s}F \! \left(s \right)\right) \left(\frac{\partial}{\partial s}\mathit{BS} \! \left(t , s\right)\right)-\left(\frac{d^{2}}{d s^{2}}F \! \left(s \right)+\frac{\frac{d}{d s}F \! \left(s \right)}{s}\right) \mathit{BS} \! \left(t , s\right)\right] G \! \left(t \right)
\end{equation}

To induce separation of variables we let $BS(t,s)=BP(s)T(t)$ and obtain
that
\begin{equation}
\label{6.12}
\frac{dT(t)}{dt}=\mu G(t)T(t)
\end{equation}
\begin{equation}
\label{6.13}
\left(\frac{d}{d s}F \! \left(s \right)\right) \left(\frac{d}{d s}BP \! \left(s \right)\right)+\left(\frac{d^{2}}{d s^{2}}F \! \left(s \right)+\frac{\frac{d}{d s}F \! \left(s \right)}{s}+\mu \right) BP \! \left(s \right) =0
\end{equation}
This equation is the same as \eqref{6.8} and therefore the formal expression 
for its solution is given by \eqref{6.9}. To compute the derivatives of $F(s)$
in this equation we use \eqref{5.3} for Case 2 and \eqref{5.9} for Case 3.

Using either of the solutions for $G(t)$ derived in Sec. $4$ 
(see e.g. \eqref{5.2a}) we obtain from \eqref{6.12} that 
\begin{equation}
\label{6.14}
T \! \left(t \right) = 
C\left(-\lambda  t +c_1 \right)^{-\frac{1}{\lambda}}
\end{equation}
It follows then that if $\lambda$ is negative then $T(t)$ is increasing 
with time. However if $\lambda$ is positive the time span for the validity 
of this expression depends on the value of $c_1$.
\subsection{Solutions for Case $2$}

To evaluate the impact of the initial mass density on the onset and strength 
of the emerging magnetic field we considered three initial profiles for $f(s)$
(and it proper derivatives) in \eqref{5.5b} and solved this equation using
MATLAB function "bvp5c".
\begin{enumerate}

\item $f(s)=1-s^2$.

\item $f(s)=1-s/10$. (this case mimics the constant $\rho$ case).

\item $f(s)=1-\sqrt{s}$.
\end{enumerate}
For each of these cases the following four values of GG were used 
$GG=[2, 1.5. 1. 0.5]$. The corresponding values of $\lambda$ and $\mu$
for each $GG$ were $\lambda=[0.0333, 0.0333, 0.0332, 0.0312]$, 
$\mu=[1.185, 0.935, 0.61, 0.40]$ .
The boundary conditions for all simulations were:
$$
f(0)=1,\,\,f(1)=0.001,\,\,\frac{df}{ds}(1)=0.
$$
Equation \eqref{6.9} was used then to compute numerically $BP(s)$.
The results of these simulations for the strength of the magnetic field 
$BP(s)$ are shown in Figures $3-5$

We plotted also in Fig. $6$ the maximum strength of the magnetic field as 
a function the parameter $a$ when the initial mass density for the three cases 
mentioned above is replaced respectively by 
$1-as^2$, $1-as/10$ and $1-a\sqrt(s)$.

The results of these simulation demonstrate the impact that the initial
mass density and its profile can have on the resulting strength of the 
magnetic field. In fact the maxima ratio for the magnetic field of
$1-s^2$ versus the other two cases is (approximately) $32$ and $15$. 

\subsection{Solutions for Case 3}

Using the same settings for initial mass density, boundary conditions,
and values of $GG$ we simulated \eqref{5.21} with $\beta=0.25$ for $\rho$
and used the results to compute $BP$ using \eqref{6.9}.  The results 
for $BP$ are shown in figures $7-9$.

\section{Conclusions}

In this paper we considered the possible emergence of a magnetic field
in an interstellar cloud due to the existence of of an electrostatic
charge. We showed that this field spikes at $s=0$ and decays 
rapidly as $s$ increases.

In these simulations (for both Case $2$ and Case $3$) the strongest magnetic
field emerges when $GG=0.5$ and the initial mass density is $1-as^2$.
These results demonstrate that different initial mass distributions and their
profiles can have strong impact on the onset and strength of the resulting
magnetic field and hence on the possible emergence of a protostar.

To simplify the model as much possible and at obtain at least some partial
analytic results and insights we considered the cloud ionization $\alpha$ 
to be constant and simplified the flow equations by assuming that all 
variables are functions of $(t,s)$ only. A more sophisticated model might 
replace these assumptions by $\alpha=\alpha(s)$ and let the flow to depend also
on $\theta$. These extensions will require, most probably, more extensive
numerical computations.  

\begin{figure}[ht!]
\includegraphics[scale=1,height=160mm,angle=0,width=180mm]{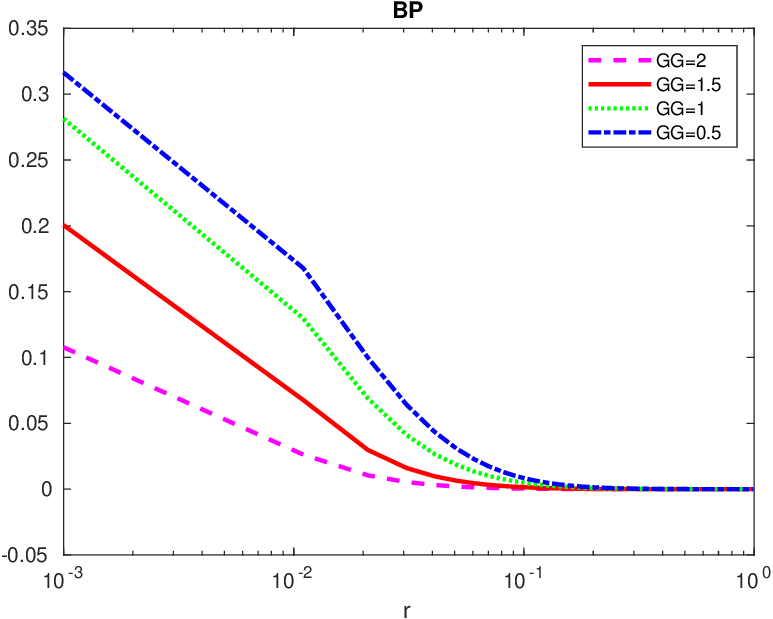}
\caption{Case 2:The magnetic field for different values of $GG$
as a function of $s$ when the initial value for $\rho$ is $1-s^2$}.
\end{figure}
\begin{figure}[ht!]
\includegraphics[scale=1,height=160mm,angle=0,width=180mm]{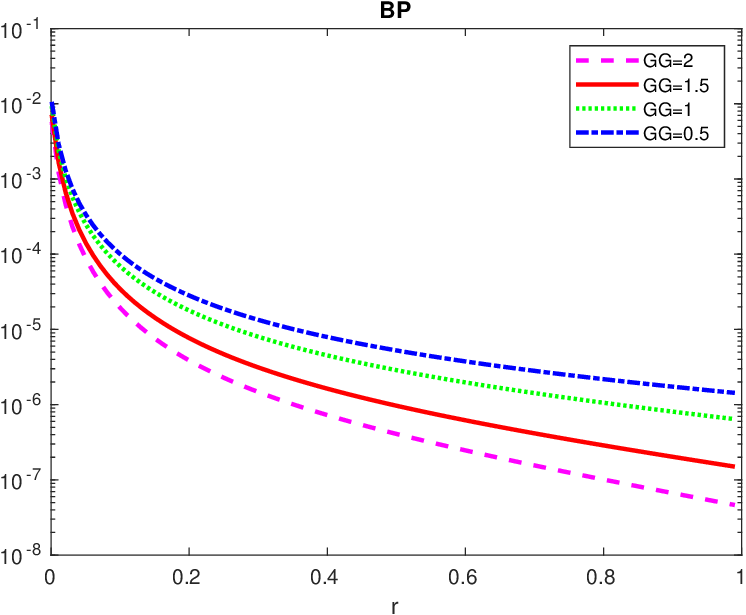}
\caption{Case 2:The magnetic field for different values of $GG$
as a function of $s$ when the initial value for $\rho$ is $1-s/10$}.
\end{figure}
\begin{figure}[ht!]
\includegraphics[scale=1,height=160mm,angle=0,width=180mm]{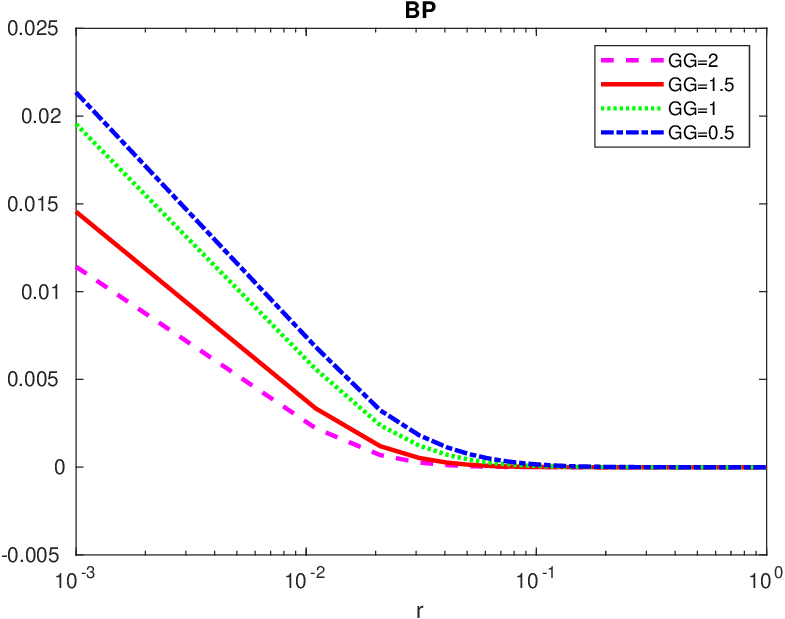}
\caption{Case 2:The magnetic field for different values of $GG$
as a function of $s$ when the initial value for $\rho$ is $1-\sqrt(s)$}.
\end{figure}
\begin{figure}[ht!]
\includegraphics[scale=1,height=160mm,angle=0,width=180mm]{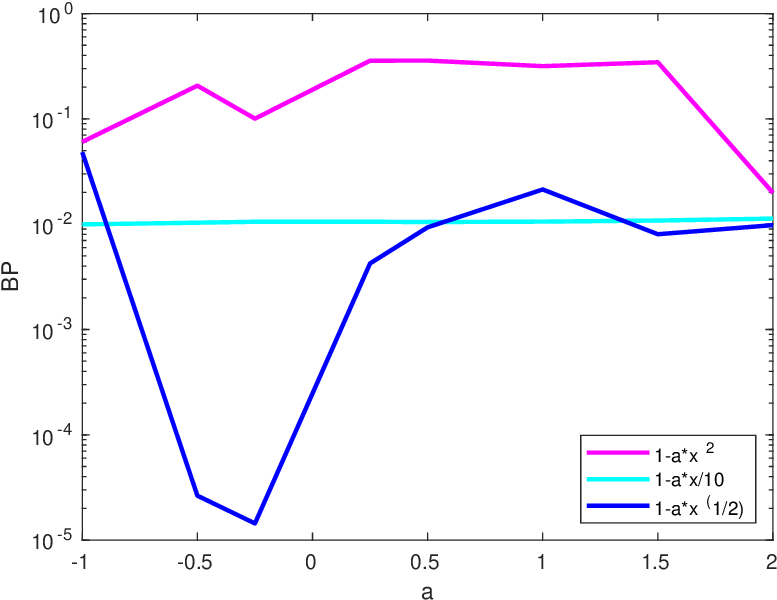}
\caption{Case 2:The maximum of magnetic field as a function of $a$ when the
initial mass density is of the form $1-as^2$, $1-as/10$ and $1-a\sqrt(s)$}
\end{figure}
\begin{figure}[ht!]
\includegraphics[scale=1,height=160mm,angle=0,width=180mm]{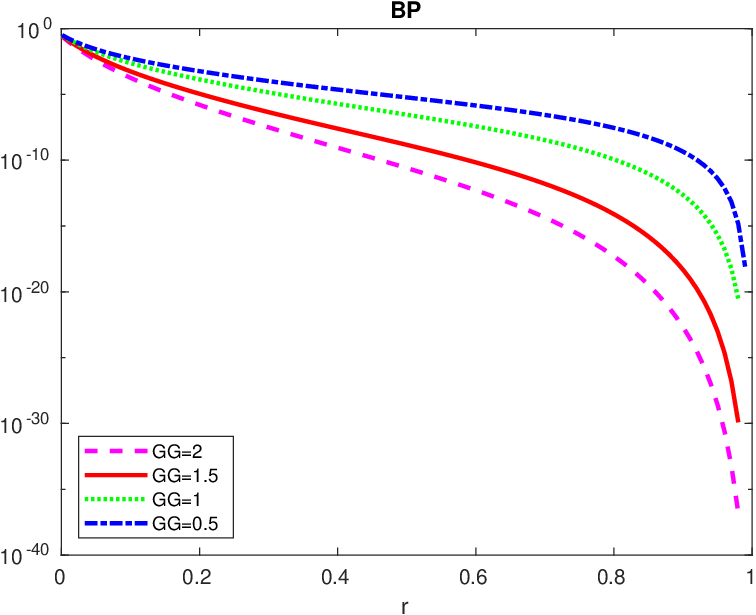}
\caption{Case 3:The magnetic field for different values of $GG$
as a function of $s$ when the initial value for $\rho$ is $1-s^2$}.
\end{figure}
\begin{figure}[ht!]
\includegraphics[scale=1,height=160mm,angle=0,width=180mm]{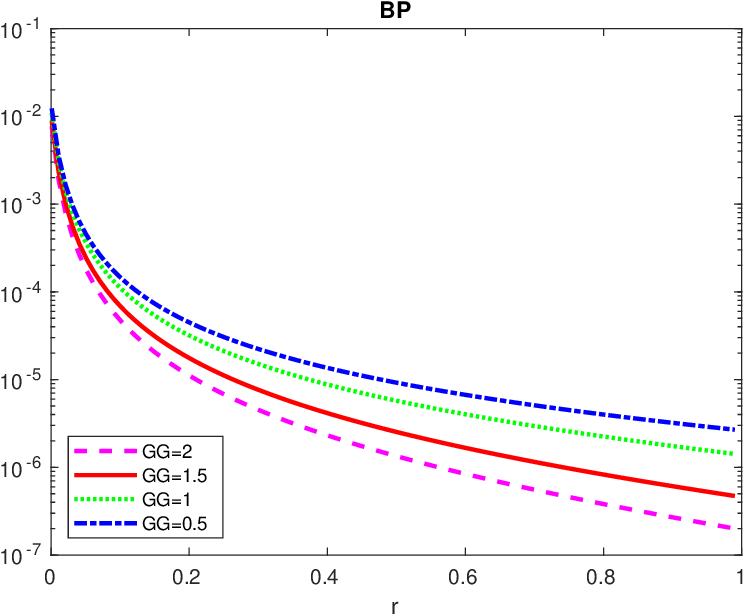}
\caption{Case 3:The magnetic field for different values of $GG$
as a function of $s$ when the initial value for $\rho$ is $1-s/10$}.
\end{figure}
\begin{figure}[ht!]
\includegraphics[scale=1,height=160mm,angle=0,width=180mm]{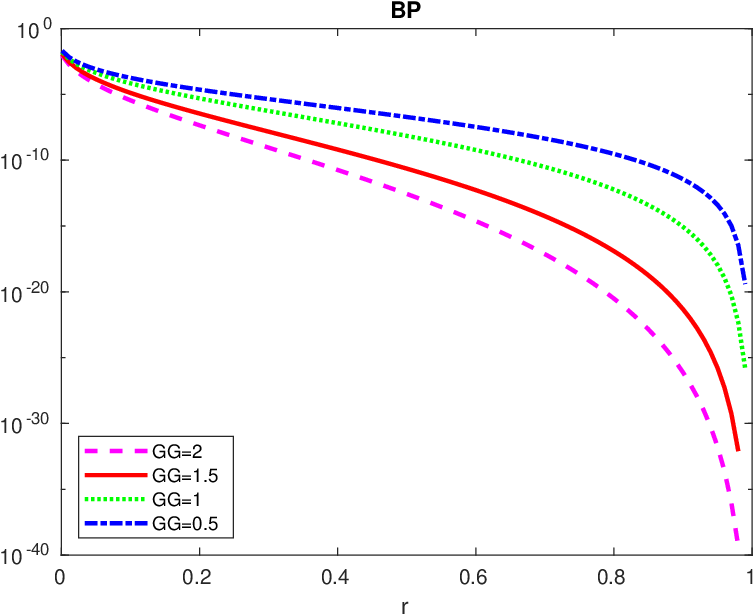}
\caption{Case 3:The magnetic field for different values of $GG$
as a function of $s$ when the initial value for $\rho$ is $1-\sqrt{s}$}.
\end{figure}

\centerline{\bf Data Availability}

\centerline{All data is in the paper}

\centerline{\bf Declaration of no conflicting interest}

The authors declare that they have no known conflicting financial
interests or personal relationships that could have appeared to influence
the work reported in this paper. 

This reseach was not funded by any agencies.

\end{document}